# Impact of off-stoichiometry on magnetic damping in epitaxial $Y_3Fe_5O_{12}$ films prepared by single-target sputtering

Kohei Ueda[1,2,3,a)], Yusuke Mori[1], Daigo Takafuji[1], Junichi Shiogai[1,3], Takanori Kida[4], Masayuki Hagiwara[4], and Jobu Matsuno[1,2,3]

[1]*Department of Physics, Graduate School of Science, The University of Osaka, Toyonaka, Osaka 560-0043, Japan*

[2]*Center for Spintronics Research Network, Graduate School of Engineering Science, The University of Osaka, Suita, Osaka 560-8531, Japan*

[3]*Spintronics Research Network Division, Institute for Open and Transdisciplinary Research Initiatives, The University of Osaka, Suita, Osaka 565-0871, Japan*

[4]*Center for Advanced High Magnetic Field Science, Graduate School of Science, The University of Osaka, Toyonaka, Osaka 560-0043, Japan*

[a)]Author to whom correspondence should be addressed: kueda@phys.sci.osaka-u.ac.jp

## ABSTRACT

Among ferrimagnetic insulators, $Y_3Fe_5O_{12}$ (YIG) has an extremely low Gilbert magnetic damping constant, which is essential for realizing long-range magnon transport in the research field of magnon spintronics. One of the established ways to fabricate epitaxial YIG thin films is sputtering using a single stoichiometric target. However, the effect of the off-stoichiometry on the structural and magnetic properties is an important issue for designing magnon spintronic devices based on the YIG film. Here, we report the impact of off-stoichiometry on lattice and magnetic properties in sputtered epitaxial YIG films. By varying the Ar pressure during sputtering, we tune the atomic ratio of Y: Fe = $x$ : 5 from stoichiometric $x$ = 3.00 to Y-deficient 2.54, while all the films retain the valence state of $Fe^{3+}$ and $Y^{3+}$. At the stoichiometric composition, the damping constant is approximately $2.02 \times 10^{-4}$, comparable to values reported for films prepared by a single target and lower than those reported using co-sputtering methods. We also clearly observe an increase in the damping constant and decrease of out-of-plane lattice spacing with decreasing $x$ from 3.00 to 2.54. These findings highlight a significant role of off-stoichiometry in determining the damping constant and lattice spacing, providing a useful strategy for designing magnon spintronic devices based on sputtered magnetic garnet films. (213 words)

# I. INTRODUCTION

The Gilbert magnetic damping constant $\alpha$ is a constant of proportionality describing energy dissipation during the precession of magnetic moment [1] and thus, is a good parameter for characterizing magnetic insulators for magnon spintronic applications [2,3]. For the efficient manipulation and propagation of spin information based on magnon transport [2,4–6], a low $\alpha$ is advantageous for a long magnon decay length. Among various magnetic insulators, yttrium iron garnet ($Y_3Fe_5O_{12}$, YIG) is a promising ferrimagnetic insulator because of its extremely low $\alpha$ ($\sim 10^{-4}$) [7]. Owing to the low $\alpha$, intriguing magnon spintronic device operations, such as magnon-based computation and long-distance magnon transport over 40 μm, have been demonstrated based on the YIG films [5].

The YIG films easily crystallize even when the Y and Fe composition ratio deviates from the stoichiometric value [15–17]. Since their magnetic properties are sensitive to structural properties such as stoichiometry or strain, film fabrication remains an intriguing subject for designing magnon-based devices. One of the established ways to fabricate YIG thin films is the sputtering method using a single stoichiometric target [8–14]. So far, fabrication of epitaxial YIG thin films has been reported using the (111)-oriented $Gd_3Ga_5O_{12}$ (GGG) substrate via various growth conditions such as off-axis system [9–11], substrate temperature [12,13], deposition pressure [8], and post-annealing [14]. In these studies, coherent growth is realized due to the small lattice mismatch between YIG ($a_{\mathrm{YIG}}$ = 1.2376 nm) and GGG (1.2383 nm). Nevertheless, the out-of-plane lattice spacings are not consistent and the reported values of $\alpha$ are scattered within $10^{-4}$ order among these studies [8–14], implying the critical influence of off-stoichiometry in the YIG films. Therefore, it is particularly important to widely tune the Y and Fe composition and clarify the role of off-stoichiometry on the damping constant and lattice spacing using the same single-target sputtering method. Such a systematic investigation may provide guidance for fabricating stoichiometric YIG films, advancing our understanding of their structural and magnetic properties.

In this work, we study the dependence of the lattice and magnetic properties of YIG films on the normalized Y/Fe atomic ratio $x$ in the range of $2.54 \leq x \leq 3.00$. Here, $x$ is defined as the atomic ratio of Y normalized to Fe = 5 (Y: Fe = $x$ : 5), with $x = 3$ corresponding to the stoichiometric value. We found that $x$ can be tuned by Ar pressure, whereas the Fe and Y are predominantly trivalent in all the YIG films. Our main finding is that $\alpha$ exhibits the lowest value near the stoichiometric composition of $x = 3.00$ and increases with decreasing $x$, while the out-of-plane lattice spacing monotonically decreases with decreasing $x$. We demonstrate tunable composition using a single-target sputtering method and clarify the effect of off-stoichiometry on the properties of epitaxial YIG films. These results may contribute to magnon spintronic device applications requiring tunable magnetic damping.

## II. EXPERIMENTAL METHODS

The YIG films were fabricated on the GGG(111) substrate by rf magnetron sputtering using a single stoichiometric target with sputtering power of 150 W and different Ar pressure $P_{Ar}$ at room temperature [14]. The as-deposited films were subsequently crystallized by *ex-situ* post-annealing at 800℃ for 8 hours in the atmosphere. The crystalline quality and thickness were characterized by *x*-ray diffraction (XRD). The surface morphology of the YIG films was determined by atomic force microscopy. The chemical composition of the YIG was estimated by inductively coupled plasma-optical emission spectrometry (ICP-OES), which is described in detail in Appendix A. The chemical composition and valence states were further investigated by X-ray photoelectron spectroscopy (XPS). Magnetic properties such as the effective magnetization ($M_{eff}$) and $\alpha$ were characterized by ferromagnetic resonance (FMR) measurement, while the saturation magnetization ($M_s$) was estimated by magnetic property measurement system (MPMS).

## III. RESULTS AND DISCUSSION

### A. Film growth and characterization

Figure 1(a) shows the XRD $2\theta$–$\theta$ scan in all the YIG films for various $P_{Ar}$, demonstrating clear Laue oscillation around the GGG(444) peak. The oscillation indicates flat surface and provides their thickness of ~50 nm and (111)-plane spacing of the film ($d_{111}$). Colored arrows indicate the diffraction peak of YIG(444). As $P_{Ar}$ decreases, the diffraction peak of YIG(444) shifts to higher $2\theta$ angles across the GGG peak, indicating shrinkage of $d_{111}$. Figure 1(b) shows the reciprocal space mapping (RSM) around YIG(642) for $P_{Ar}$ = 3.0 and 0.4 Pa, where the horizontal and vertical axis correspond to the YIG($10\overline{1}$) and YIG(111), respectively. In spite of the change in vertical position of $d_{111}$ (red dotted line) across the GGG (black dotted line), ($10\overline{1}$)-plane spacing of the film ($d_{10\overline{1}}$) is fully locked to the substrate, evidencing coherently strained films. Hence, all the diffraction data illustrate that the YIG film is epitaxially grown on the GGG(111) substrate. As shown in Fig. 1(c), atomic force micrographs for $P_{Ar}$ = 3.0 and 0.4 Pa reveal atomically flat surfaces with root-mean-square roughnesses of 0.2–0.4 nm, consistent with the observed Laue oscillation.

Figure 1(d) shows the $P_{Ar}$ dependence of $d_{111}$ and $d_{10\overline{1}}$, obtained by RSM around (642) as shown in Fig. 1(b). In the high $P_{Ar}$ regime of $1.5 < P_{Ar} \leq 3.0$ Pa (green shaded area), both $d_{111}$ and $d_{10\overline{1}}$ remain nearly constant. On the other hand, in the low $P_{Ar}$ regime, the $d_{111}$ starts to decrease with decreasing $P_{Ar}$, whereas the $d_{10\overline{1}}$ remains constant due to the coherent growth. Figure 1(e) shows the $P_{Ar}$ dependence of the Y : Fe atomic ratio ($x$ : 5), estimated from the ICP (red closed circles) and XPS (blue open diamonds) measurements. The detailed analysis for the XPS result is described in the section III. B. The Y:Fe atomic ratio shows an almost stoichiometric value of $x$ ~ 3.00 in $1.5 < P_{Ar} \leq 3.0$ Pa, which we refer to as stoichiometric regime (green shaded area).

Below $P_{Ar}$ = 1.5 Pa, $x$ decreases down to 2.54 at $P_{Ar}$ = 0.4 Pa. These results demonstrate that both the Y/Fe atomic ratio and the out-of-plane lattice spacing can be systematically tuned by varying $P_{Ar}$ below 1.5 Pa. On the other hand, the YIG films in the stoichiometric regime are under in-plane compressive strain considering that $d_{10\bar{1}}$ is slightly shortened from the bulk value $d_{10\bar{1}}^{\text{bulk}} = a_{\text{YIG}}/\sqrt{2}$ (blue dashed line), which is consistent with larger $d_{111}$ value than the bulk value $d_{111}^{\text{bulk}} = a_{\text{YIG}}/\sqrt{3}$ (red dashed line).

Moreover, we consider the possible influence of an intermediate layer at the YIG/GGG interface on magnetic damping. Previous reports have pointed out that the intermediate layer of a few nm thick is possibly formed by a diffusion of Gd and Ga at YIG/GGG interface [7,11,12]. Our result based on the RSM confirms an obvious suppression of lattice relaxation along $d_{10\bar{1}}$ direction due to the relatively small lattice mismatch. Thus, further study with structural analysis is required to discuss the presence of the intermediate layer and homogeneity of composition depth profile.

## B. Valence state and surface chemical composition

We performed the XPS measurements to identify the elemental valence and surface chemical composition of the samples. Figure 2(a) shows the XPS core spectra of Fe $2p$. The significant peak around the binding energy of 711 eV corresponds to the Fe $2p_{3/2}$ while that around 724 eV corresponds to the Fe $2p_{1/2}$ peak. In addition, Fe $2p_{3/2}$ satellite peaks, which originate from $Fe^{3+}$, are located at higher binding energies. These main and satellite peak positions seem to have little dependence on $P_{Ar}$. These results provide evidence that Fe is predominantly in the $Fe^{3+}$ valence state in all the YIG films [18–23]. To discuss the chemical composition, we further investigated the core spectra. Figures 2(b) and 2(c) show representative Fe $2p$ and Y $3d$ core-level spectra, respectively, for $P_{Ar}$ = 1.5 Pa, together with fits using Lorentzian–Gaussian curves. In the Fe $2p$ spectra, the fitting included $Fe^{3+}$ $2p_{3/2}$ peak located at 711.1 eV, $Fe^{2+}$ $2p_{3/2}$ peak located at 710.1 eV, $Fe^{3+}$ $2p_{1/2}$ peak located at 724.6 eV, $Fe^{2+}$ $2p_{1/2}$ peak located at 723.4 eV, along with two satellite peaks [20,22]. The fitting indicates a dominant $Fe^{3+}$ contribution, with a smaller component assigned to $Fe^{2+}$ [24]. In the Y $3d$ spectra, Y $3d_{5/2}$ and Y $3d_{3/2}$ peaks are located at 157.1 eV and 159.2 eV, respectively, indicating the valence state of $Y^{3+}$ [21–23]. Note that the Y $3d$ spectra for all the films have little dependence on $P_{Ar}$ in the peak position.

Next, to estimate chemical composition of the YIG, we followed Eq. (1) [25]:

$$\text{Y/Fe} = \frac{\frac{I_{\text{Y}}}{S_{\text{Y}}}}{\frac{I_{\text{Fe}^{3+}} + I_{\text{Fe}^{2+}}}{S_{\text{Fe}}}} \qquad (1)$$

where the $I_{Y}$ is a sum of intensities of peaks Y $3d_{5/2}$ and Y $3d_{3/2}$; the $I_{Fe}^{3+}$ is a sum of the intensities of peaks $Fe^{3+}$ $2p_{3/2}$ and $Fe^{3+}$ $2p_{1/2}$; the $I_{Fe}^{2+}$ is a sum of the intensities of peaks $Fe^{2+}$ $2p_{3/2}$ and $Fe^{2+}$ $2p_{1/2}$; the $S_Y$ = 2.175 is the sensitivity factor of Y $3d$; and $S_{Fe}$ = 2.957 is the sensitivity factor of Fe $2p$. Here, we multiplied the Y/Fe by 5 in line with the analysis from the ICP measurement. The XPS-derived values of $x$ range from 3.39 to 4.16, higher than the ICP-OES-derived values of 2.54–3.01. Nevertheless, both measurements show a similar dependence of $x$ on $P_{Ar}$. To facilitate comparison in Fig. 1(e), the XPS-derived values were multiplied by a scaling factor of $3.01/4.16 \approx 0.72$, so that the maximum values obtained by the two methods coincide. The agreement in the $P_{Ar}$ dependence supports the systematic control of the Y/Fe ratio in our YIG films.

Finally, we discuss possible point defects associated with the reduced Y/Fe ratio. Assuming trivalent Fe and Y, Y-site vacancies would require charge compensation, for example by oxygen vacancies. However, thermogravimetric measurements of bulk YIG have shown that oxygen deficiencies are very small under equilibrium conditions [26]. Alternatively, Fe-on-Y antisite defects, which do not require oxygen vacancies for charge compensation, may contribute to the reduced Y/Fe ratio [15].

## C. Magnetic characterization

Next, we focus on the impact of stoichiometry on magnetic properties such as $\alpha$, $M_s$, and $M_{eff}$. The $M_s$ was measured by MPMS at 300 K, confirming in-plane magnetized YIG film for all the $P_{Ar}$. To estimate $M_{eff}$ and $\alpha$, the FMR measurements [8,9] were carried out at room temperature, which is well below the Curie temperature of the bulk YIG ~ 560 K [27,28]. Figure 3(a) illustrates FMR measurement setup. The YIG films were placed on a coplanar waveguide, where the film experiences the radio frequency (rf) field ($B_{rf}$) generated by an injection of the rf current ($I_{rf}$) at fixed frequency ($f$) from vector network analyzer (VNA). The response of the FMR was detected by VNA via a transmitted signal S21, when sweeping external magnetic field ($B_{ext}$). Figure 3(b) shows the typical FMR spectra for 2.0 ($x$ ~ 3.00) and 0.4 ($x$ ~ 2.54) Pa at $f$ = 11.5 GHz. The spectra were fitted with Lorentzian function to obtain the resonance field ($B_{res}$) and the linewidth ($\Delta B$). We obtain $B_{res}$ = 335.8 mT and $\Delta B$ = 0.57 mT for 2.0 Pa while $B_{res}$ = 356.5 mT and $\Delta B$ = 1.96 mT for 0.4 Pa. We further quantify $M_{eff}$ from relation between $B_{res}$ and $f$ in Fig. 3(c) based on the Kittel equation for FMR in the in-plane configuration [29–31],

$$f = \frac{\gamma}{2\pi}\sqrt{B_{\mathrm{res}}(B_{\mathrm{res}} + M_{\mathrm{eff}})}, \quad (2)$$

where $\gamma$ is a gyromagnetic ratio. We find the $M_{eff}$ = 164.1 ± 0.2 mT for 2.0 and 114.2 ± 0.2 mT for 0.4 Pa. The $\alpha$ is also extracted from the $f$ dependence of $\Delta B$ in Fig. 3(d) by fitting the data with the standard linear relation [29–31],

$$\Delta B = \Delta B_0 + \frac{4\pi\alpha}{\gamma} f, \quad (3)$$

where the zero-frequency linewidth $\Delta B_0$ is typically attributed to sample inhomogeneity [29–31]. The slope yields $\alpha = (2.12 \pm 0.69) \times 10^{-4}$ for 2.0 and $(18.60 \pm 1.20) \times 10^{-4}$ for 0.4 Pa. The nearly linear dependence of $\Delta B$ on $f$ in Fig. 3(d) allows us to exclude a significant contribution from two-magnon scattering [8,32–34].

Figure 3(e) shows $P_{Ar}$ dependence of $M_{eff}$ and $M_s$. While $M_s$ remains nearly constant with $P_{Ar}$, $M_{eff}$ strongly depends on $P_{Ar}$: it is comparable to $M_s$ in the stoichiometric regime but decreases below $P_{Ar} = 1.5$ Pa, reaching a value approximately 30% lower at 0.4 Pa. The condition $M_{eff} < M_s$ for $P_{Ar} < 1.5$ Pa indicates the presence of a small contribution of perpendicular magnetic anisotropy. It has been reported that the perpendicular magnetized YIG film is achieved by replacing the GGG substrate with other substrates introducing the in-plane tensile strain as large as ~ +1% [35–39]. The tensile strain in the off-stoichiometric regime examined in our study is about +0.19%, which is not sufficiently strong to obtain the perpendicular magnetized YIG film on the GGG substrate with a small lattice mismatch even for the Y-deficient YIG film.

The impact of off-stoichiometry is more pronounced on $\alpha$ compared to $M_{eff}$ and $M_s$, as shown in Fig. 3(f). The almost constant value of $\alpha \sim 2.02 \times 10^{-4}$ in the stoichiometric regime is comparable to the lowest value ever reported using single sputtering target [8,9]. On the other hand, in the off-stoichiometry regime, a tenfold increase of $\alpha$ is observed from the lowest value, indicating that $\alpha$ is much more sensitive to off-stoichiometry than $M_{eff}$ and $M_s$. Furthermore, we would like to comment on the in-plane strain effect on $\alpha$. Previous study has shown that $\alpha$ is little affected by the substrate materials, which exhibit the tensile strain ~ +0.3% on the $Y_3Sc_2Ga_3O_{12}$ substrate and +0.04% on GGG substrates [40]. By considering that the strain magnitude is comparable to our study here, we expect that the off-stoichiometry has even more dominant contribution to the increased $\alpha$.

## D. Impact of off-stoichiometry on lattice spacing and damping

To clarify the impact of off-stoichiometry on the lattice spacing and magnetic damping, we plot $\sqrt{3}d_{111}$ and $\alpha$ as a function of the Y: Fe ratio in Figs. 4(a) and 4(b), respectively. The increase of $\alpha$ in off-stoichiometric YIG films can arise from enhanced Gilbert damping associated with cation-site defects and/or additional FMR linewidth broadening due to two-magnon scattering. However, the nearly linear dependence of $\Delta B$ on $f$ in Fig. 3(d) allows us to exclude a significant contribution from two-magnon scattering. Therefore, the observed increase in $\alpha$ may reflect enhanced Gilbert damping associated with cation-site defects. For comparison, the blue open squares in Figs. 4(a) and 4(b) represent the results of the previous co-sputtering study [41]. Our single-target films clearly show a monotonic decrease of $\alpha$ and an increase of $\sqrt{3}d_{111}$ as $x$ increases from approximately 2.54 to the stoichiometric value 3.00. These trends are qualitatively consistent with the previous co-sputtering study over the overlapping composition range, although the $\alpha$ values of our off-stoichiometric films are substantially lower. In the Fe-rich composition range investigated in this study, $Fe^{3+}$ ions may occupy the dodecahedral $Y^{3+}$ sites, forming Fe-on-Y antisite defects, as suggested by first-principles calculations [15]. Such defects, discussed in Sec. III B as a possible origin of the reduced Y/Fe ratio, could also contribute to the observed variations in $\alpha$ and $\sqrt{3}d_{111}$. The lower $\alpha$ obtained using a single target at comparable compositions may reflect differences in defect populations between the two sputtering methods. Further structural characterization is required to examine this possibility.

To express the observed composition dependence of $\alpha$ in terms of the deviation from stoichiometry, Fig. 4(c) shows $\alpha$ as a function of the relative Y deficiency, defined as $(1 - x/3) \times 100\%$. The inset shows $\alpha/\alpha_{min}$ as a function of the relative Y deficiency. For relative Y deficiencies up to 10%, $\alpha$ remains on the order of $10^{-4}$ with $\alpha/\alpha_{min}$ increasing by a factor of two to three. Those $\alpha$ values are considered suitable for magnon-based measurement [2,3]. For relative Y deficiencies of 10–15%, $\alpha$ reaches the order of $10^{-3}$, corresponding to an approximately tenfold increase in $\alpha/\alpha_{min}$. Thus, the relative Y deficiency provides a useful indicator for assessing the quality of YIG films prepared by single-target sputtering.

## IV. CONCLUSION

In conclusion, we have investigated the impact of off-stoichiometry on the lattice and magnetic properties of epitaxial YIG films prepared by single-target sputtering. By varying the normalized Y/Fe atomic ratio $x$ from 2.54 to 3.00, we observed remarkable changes in the out-of-plane lattice spacing $d_{111}$, effective magnetization $M_{eff}$, and damping constant $\alpha$, while $M_s$ remained nearly constant. The Fe and Y were predominantly trivalent in all the YIG films. We demonstrated that the lowest $\alpha$ was obtained near the stoichiometric composition of $x$ ~ 3.00, while the $\alpha$ values of our off-stoichiometric films were substantially lower than those reported for films prepared by co-sputtering. Low-damping YIG films are desirable for magnon spintronic devices requiring long magnon propagation lengths. Our results provide a guideline for fabrication of highly functional YIG films using a cost-effective sputtering method with a single target. Such low $\alpha$-YIG films have also enabled quantitative imaging of magnon propagation using diamond quantum sensors [42,43]. Furthermore, considering the importance of damping in ferrimagnetic dynamics near magnetic compensation in rare earth iron garnets [44–46], single-target sputtering may also be useful for studying composition-dependent magnon dynamics in other ferrimagnetic oxide thin films.

## APPENDIX A: Description of method, calibration, and estimation for Y: Fe atomic ratio on the ICP measurement

For ICP measurements, the YIG films and GGG substrates were fully dissolved by microwave-assisted digestion with a mixture of $HNO_3$ and HCl solutions at 200℃ for 20 minutes. The calibration was performed to obtain the relation between signal intensity and dilution concentration using standard solutions of Fe and Y, where the wavelength is set at 259.940 nm for Fe and 371.029 nm for Y. The mass concentrations of Y ($C_{\mathrm{Y}}$) and Fe ($C_{\mathrm{Fe}}$) were determined from the calibration curves, while the oxygen content could not be determined by this method. Next, we calculated the ratio of Y/Fe via $\frac{C_{\mathrm{Y}}/M_{\mathrm{Y}}}{C_{\mathrm{Fe}}/M_{\mathrm{Fe}}}$, where the $M_{\mathrm{Y}}$ and $M_{\mathrm{Fe}}$ are their molar mass of Y atom and Fe atom, respectively. Here, we normalized the atomic ratio by 5 for Fe, corresponding to the stoichiometric Y: Fe ratio of 3: 5. Thus, the Y: Fe atomic ratio is defined as $x$: 5 in this study.

## ACKNOWLEDGEMENT

The authors thank Yoichi Shiota and Tomonori Arakawa for technical support on FMR measurement, Takeshi Hirano for ICP-OES measurement, and Kazuyo Omura for XPS measurement. This work was partly carried out at the Center for Advanced High Magnetic Field Science in the University of Osaka under the Visiting Researcher’s Program of the Institute for Solid State Physics, the University of Tokyo, and was the result of using research equipment shared in MEXT Project for promoting public utilization of advanced research infrastructure (Program for supporting construction of core facilities) Grant Number [JPMXS0441200025]. This work was partly performed under the GIMRT Program of the Institute for Materials Research, Tohoku University (Proposal No. 202512-CRKEQ-0022). This work was also supported by JSPS KAKENHI (JP22H04478, JP24H01666 and JP24K00924), JST-CREST (JPMJCR1901), and the MEXT “Spintronics Research Network of Japan (Spin-RNJ)”. We acknowledge stimulating discussions at the meeting of the Cooperative Research Project of the Research Institute of Electrical Communication, Tohoku University.

## ORCID iDs

Kohei Ueda: https://orcid.org/0000-0003-4967-2249
Junichi Shiogai: https://orcid.org/0000-0002-5464-9839
Takanori Kida: https://orcid.org/0000-0003-3650-3534
Masayuki Hagiwara: https://orcid.org/0000-0002-1087-521X
Jobu Matsuno: https://orcid.org/0000-0002-3018-8548

## AUTHOR DECLARATIONS

Conflict of Interest

The authors have no conflicts to disclose.

## AUTHOR CONTRIBUTIONS

K. Ueda: Conceptualization (lead); Data Curation (equal); Visualization (lead); Writing/Original Draft Preparation (lead). Y. Mori: Data Curation (lead); Formal Analysis (lead); Visualization (equal). D. Takafuji: Data Curation (equal). J. Shiogai: Visualization (equal); Writing/Review & Editing (lead). T. Kida: Methodology (supporting); Resources (supporting). M. Hagiwara: Methodology (supporting); Resources (supporting); Writing – review & editing (supporting). J. Matsuno: Conceptualization (supporting); Writing/Review & Editing (supporting).

## DATA AVAILABILITY

The data that support the findings of this study are available from the corresponding authors upon reasonable request.

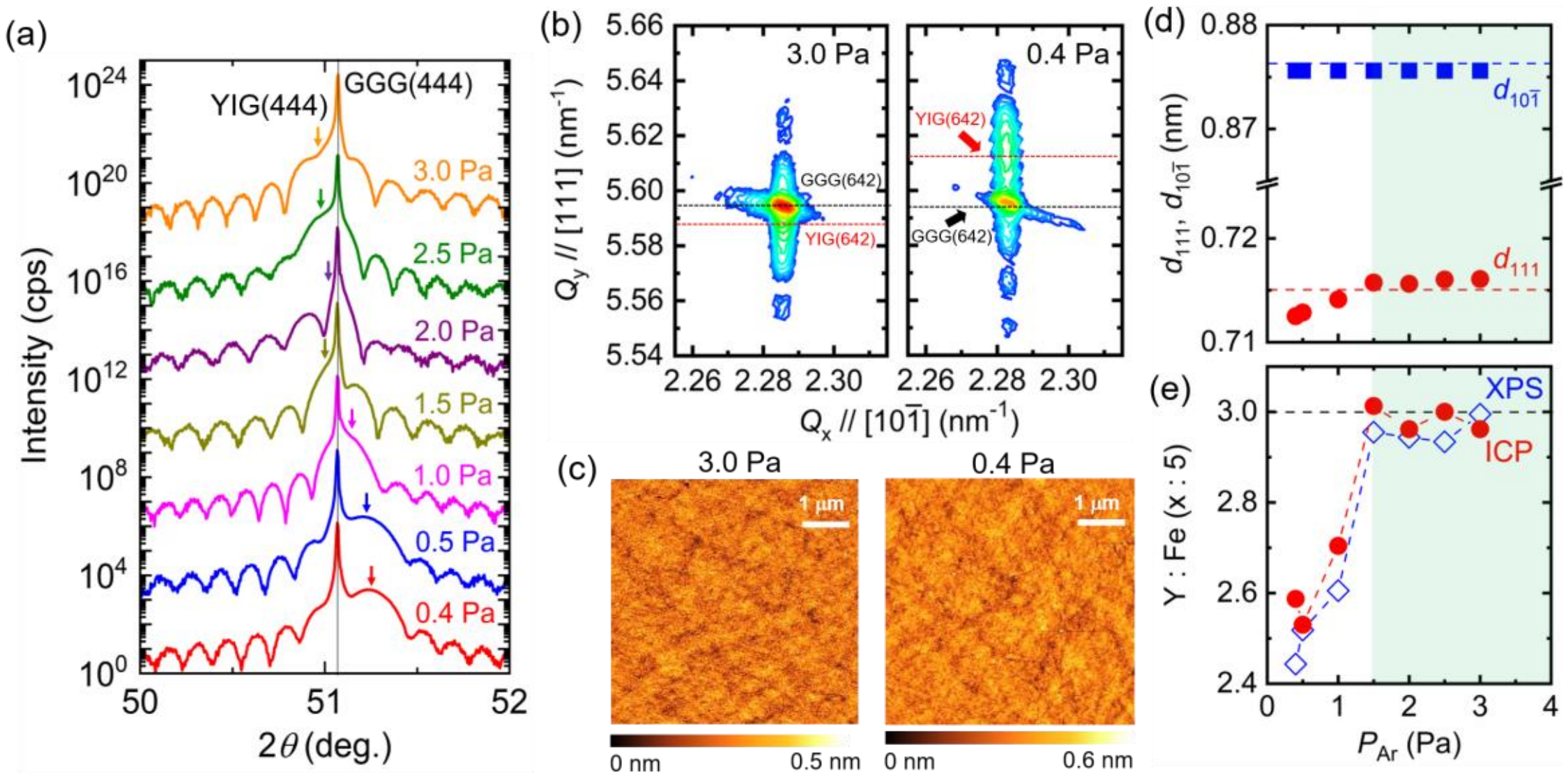

**Fig. 1.** (a) X-ray diffraction $2\theta$-$\theta$ scans of epitaxial $Y_3Fe_5O_{12}$ (YIG) films grown on $Gd_3Ga_5O_{12}$ (GGG) (111) substrates at various Ar pressures ($P_{Ar}$). The colored arrows and the vertical black line represent diffraction peaks of the YIG (444) and the GGG(444), respectively. (b) Reciprocal space mappings around the (642) reflection for YIG films deposited at $P_{Ar}$ = 3.0 and 0.4 Pa. Red and black arrows indicate the diffraction peaks of the YIG (642) and GGG (642), respectively. (c) Atomic force micrographs of the corresponding films of (b). (d) $P_{Ar}$ dependence of out-of-plane ($d_{111}$) and in-plane ($d_{10\bar{1}}$) lattice spacings. The red and blue dashed lines represent the respective bulk values of $d_{111}$ and $d_{10\bar{1}}$. (e) $P_{Ar}$ dependence of the Y: Fe atomic ratio ($x$:5) determined by ICP-OES (red circles) and XPS (blue open diamonds). The XPS-derived values are multiplied by a factor of 0.72. The horizontal dashed line indicates the stoichiometric value ($x = 3$). The green shaded regions in (d) and (e) indicate the stoichiometric regime.

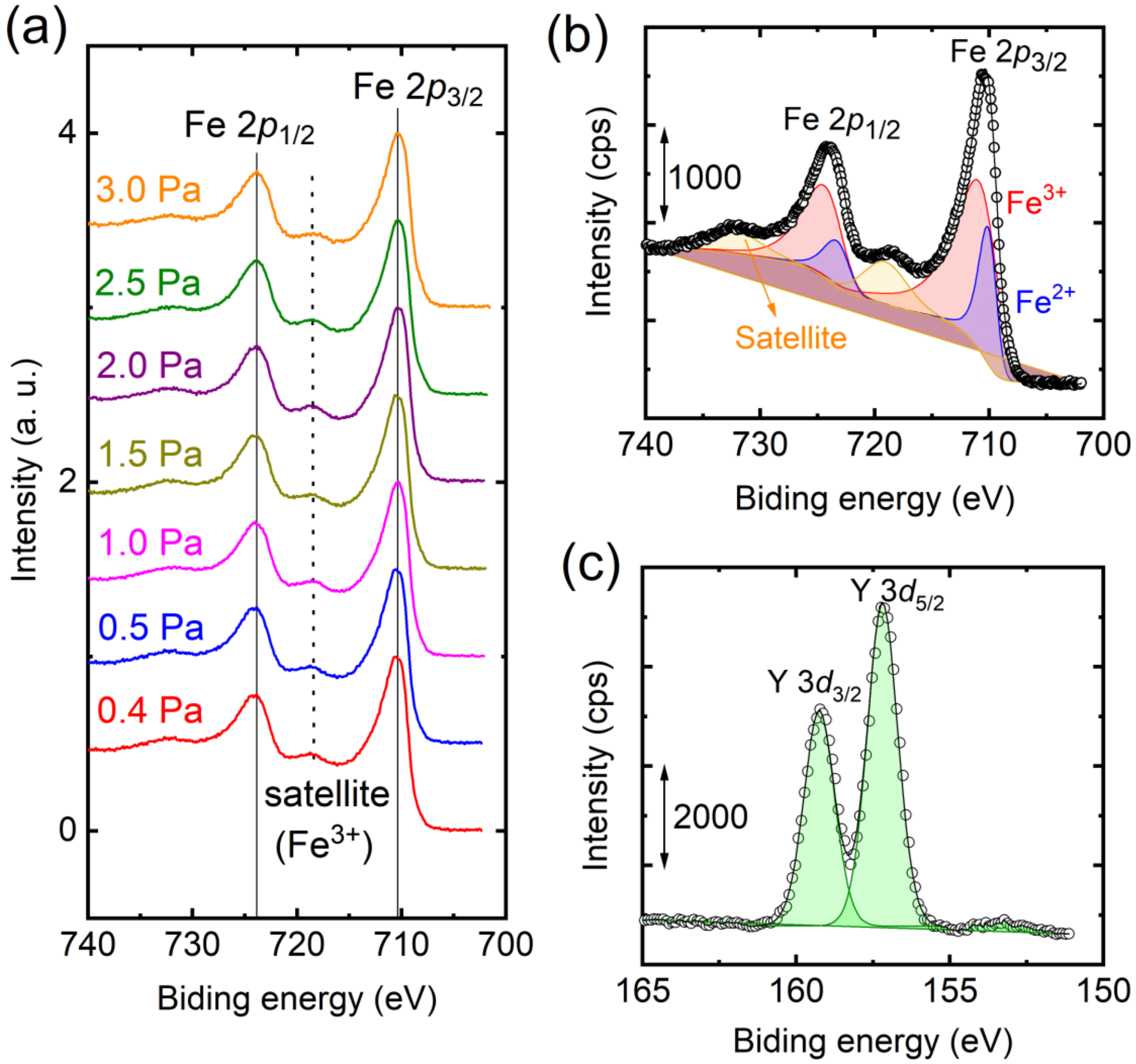

**Fig. 2.** (a) XPS core-level spectra for Fe $2p$ in YIG films at various Ar pressures. The solid vertical lines indicate the positions of Fe $2p_{1/2}$ and Fe $2p_{3/2}$ peaks, respectively. The dotted line indicates the main satellite peak for $Fe^{3+}$. (b) Representative XPS core-level spectrum of Fe $2p$ for 1.5 Pa. The red, blue, and yellow shaded areas represent the $Fe^{3+}$, $Fe^{2+}$, and $Fe^{3+}$ satellite components, respectively. (c) The corresponding Y $3d$ core-level spectrum.

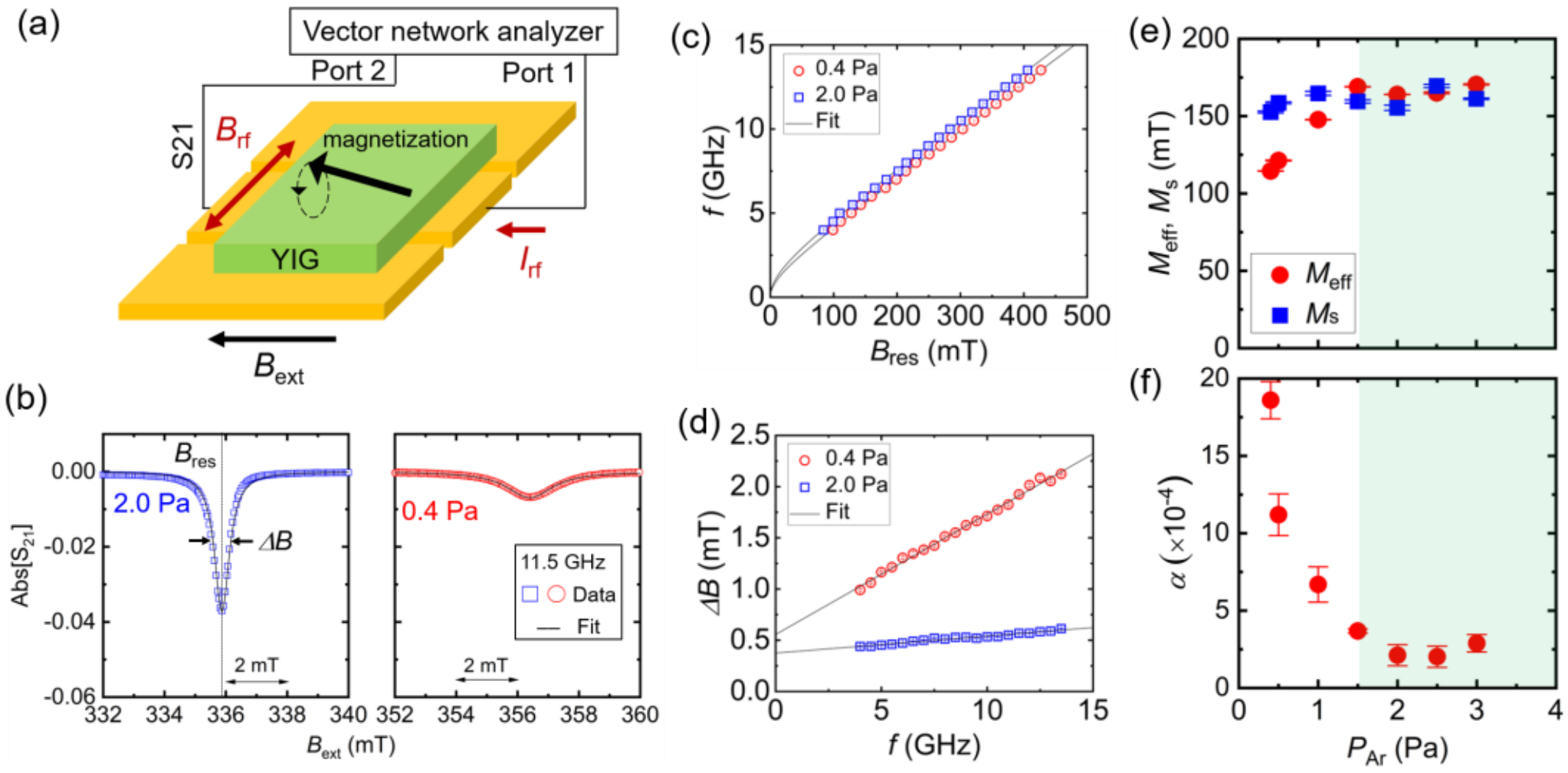

**Fig. 3.** (a) Setup for measurement of ferromagnetic resonance (FMR) with YIG film. The $I_{rf}$ and $B_{rf}$ represent radio frequency current and field, respectively. The $B_{ext}$ is external magnetic field. (b) Representative FMR spectra with 2.0 and 0.4 Pa at frequency $f$ = 11.5 GHz. The $B_{res}$ and $\Delta B$ indicate resonance field and width, respectively. (c) The $B_{res}$ dependence of $f$ with 2.0 and 0.4 Pa. (d) The $f$ dependence of $\Delta B$ with 2.0 and 0.4 Pa. The $P_{Ar}$ dependence of (e) effective magnetization ($M_{eff}$) and saturation magnetization ($M_S$), and (f) Gilbert magnetic damping constant ($\alpha$). The highlight indicates the stoichiometric regime.

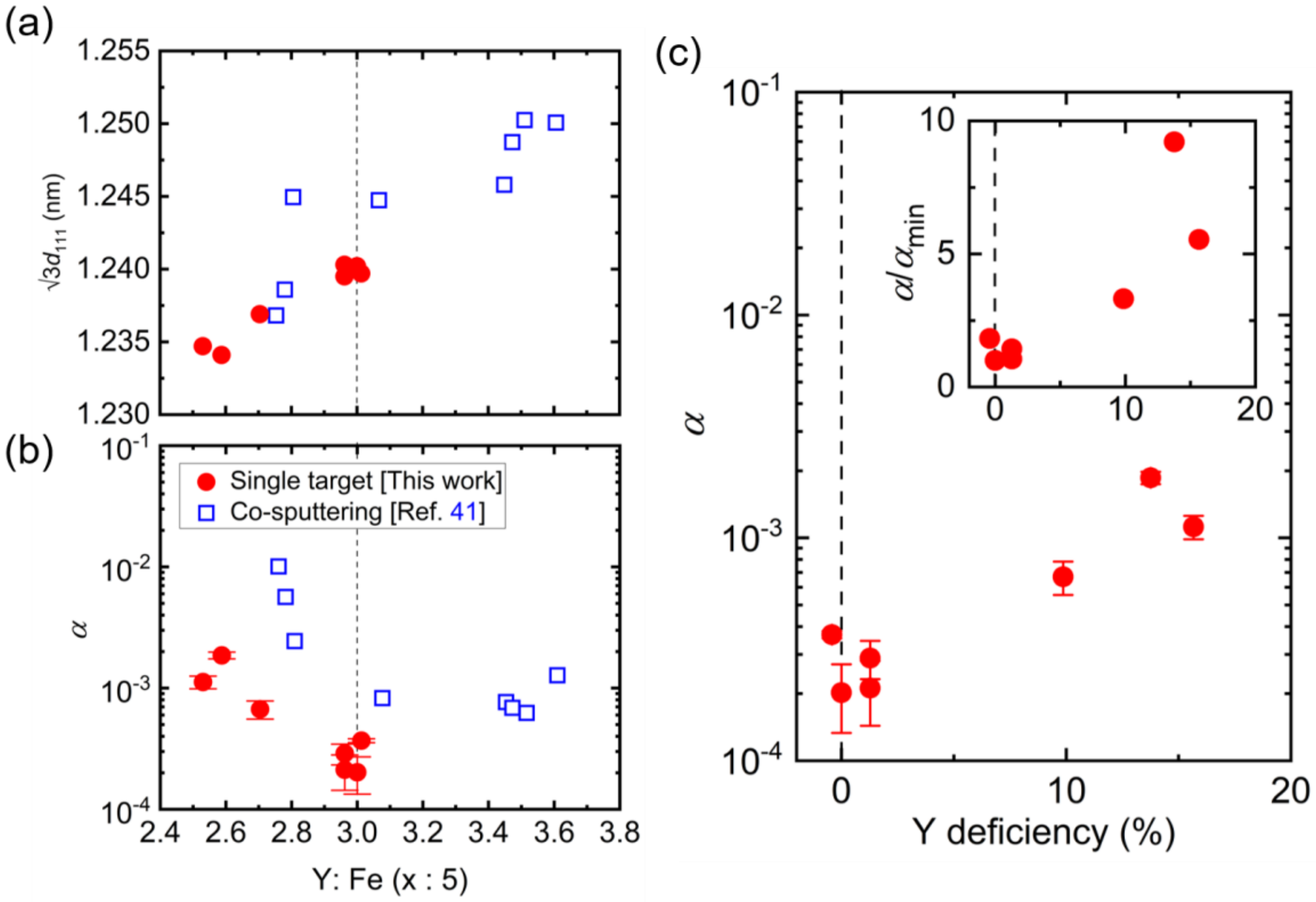

**Fig. 4.** The Y: Fe atom ratio dependence of (a) $\sqrt{3}d_{111}$ and (b) $\alpha$. The data points are obtained from sputtering method using single target (this work, red circles) and co-sputtering (Ref. 41, blue open squares). The vertical dashed line indicates the stoichiometric composition of YIG film. (c) The relative Y deficiency dependence of $\alpha$ and (inset) $\alpha/\alpha_{min}$. The relative Y deficiency is calculated through $(1 - x/3) \times 100\%$